\documentclass[aps,prl,amsmath,amssymb,floatfix,twocolumn,amsmath,superscriptaddress,twocolumn,nofootinbib,tighten,letterpaper]{revtex4-2}
\usepackage[colorlinks,linkcolor=blue,citecolor=blue,urlcolor=blue]{hyperref}

\usepackage{tikz}
\usepackage{lmodern}

\usepackage{amsbsy}
\usepackage{amsthm}
\usepackage[autostyle]{csquotes}
\usepackage{setspace}
\usepackage{svg}
\usepackage{bm}
\usepackage{placeins}

\usepackage{tabularray}
\definecolor{RowColor}{rgb}{0.88,1,0.9}

\usepackage{textgreek}

\usepackage{multirow}
\usepackage{subfigure}
\usepackage{color}
\usepackage{mathrsfs}
\usepackage{hyperref}
\usepackage[normalem]{ulem}
\usepackage{bm}

\usepackage{amssymb}   
\usepackage{amsmath}

\usepackage{amsfonts, relsize}
\usepackage{graphics}
\usepackage{graphicx}
\usepackage{subfigure}
\usepackage{hyperref}
\usepackage{color}
\usepackage{comment}

\usepackage{xcolor}

\begin{document}

\title{Hilbert space staggering for model non-Hermitian operators}

\author{Priyanshi Bhasin}
\affiliation{Department of Physics, Indian Institute of Science, Bangalore 560012, India}
\affiliation{Department of Applied Sciences and Humanities, COEP Technological University, Pune 411005, India}

\author{Bitan Roy}
\affiliation{Department of Physics, Lehigh University, Bethlehem, Pennsylvania 18015, USA}
\affiliation{Department of Physics, Indian Institute of Science, Bangalore 560012, India}

\begin{abstract}
A family of non-Hermitian operators ($\hat{h}_{\rm NH}$), obtained by augmenting a Hamiltonian ($\hat{h}_0$) with a \emph{masslike} anti-Hermitian term ($\hat{h}_0\hat{h}_{\rm mass}$), where the Hermitian mass matrix $\hat{h}_{\rm mass}$ anticommutes with $\hat{h}_0$ and squares to unity, exhibits a real definite spectrum over an extended parameter regime while preserving the characteristic density of states of $\hat{h}_0$, up to an overall scale factor. Then $\hat{h}_{\rm NH}$ shows a peculiar phenomenon, which we term \emph{Hilbert space staggering}: the expectation values of $\hat{h}_{\rm mass}$ exhibit a pattern of symmetry breaking with \emph{opposite signs} in the Hilbert spaces of the right and left eigenvectors of $\hat{h}_{\rm NH}$, whereas its biorthogonal expectation value remains \emph{uniform}, irrespective of boundary conditions and filling fractions (half or full). We showcase such a phenomenon on bipartite lattices in different dimensions and establish its robustness by \emph{slightly} relaxing the requisite algebraic properties of $\hat{h}_{\rm mass}$. Experimental platforms for observing Hilbert space staggering are discussed.
\end{abstract}

\maketitle

\begin{figure}[b!]
    \includegraphics[width=0.95\linewidth]{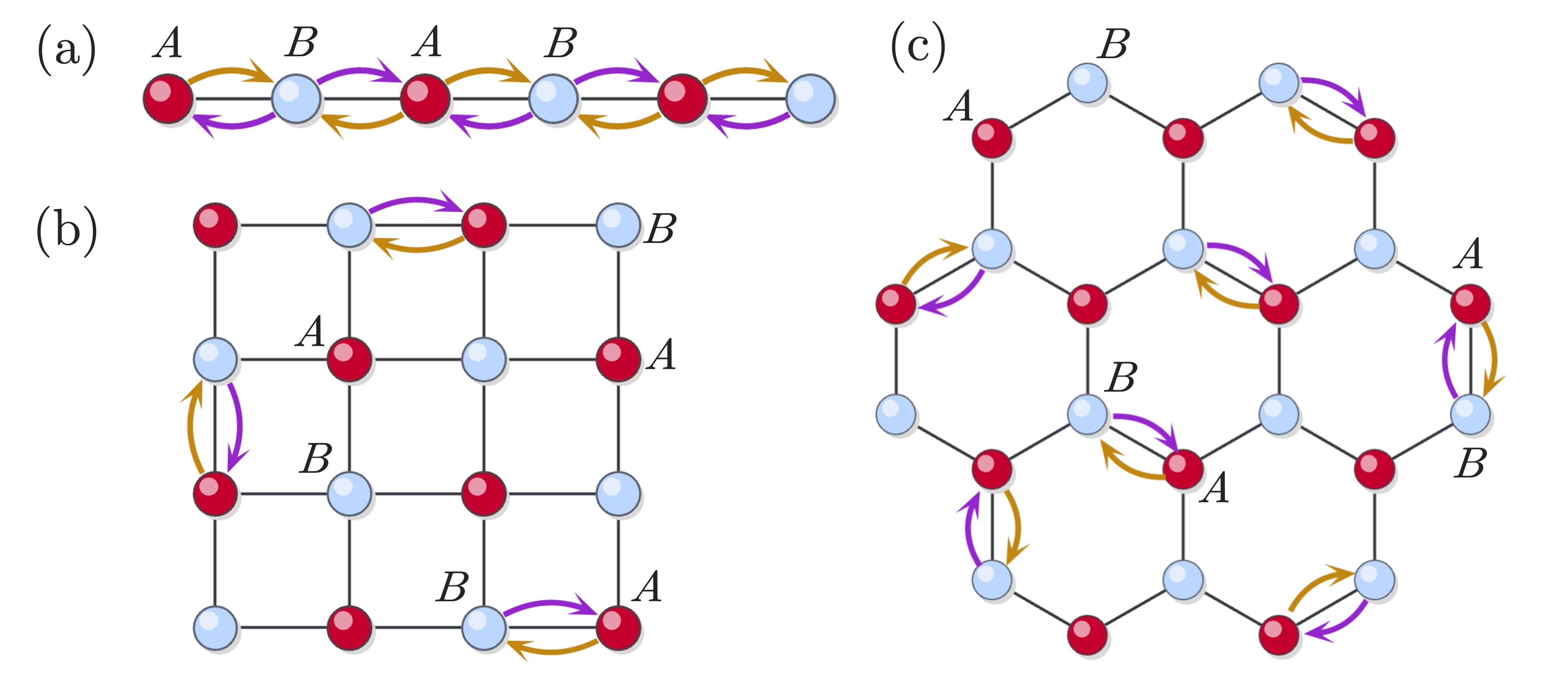}
    \caption{Schematic representations of unequal hopping amplitudes in opposite directions in non-Hermitian (NH) (a) 1D chain, (b) square lattice, and (c) honeycomb lattice are explicitly shown by arrows with different colors for only a few pairs of the nearest-neighbor sites, described by Eqs.~\eqref{eq:NH_general} and~\eqref{eq:bipartite}. Here, $\hat{h}_0$ stems from a NN hopping Hamiltonian and $\hat{h}_{\rm mass}$ represents on-site potential with a staggered pattern on the sites belonging to $A$ and $B$ sublattices. The hopping amplitudes in the direction of golden (magenta) arrows are proportional to $1-\alpha$ ($1+\alpha$), where the real parameter $\alpha$ measures the strength of non-Hermiticity. The resulting Hilbert space staggering are shown in Figs.~\ref{Fig:1d_2d_3d}-\ref{Fig:1D_sem_kek_hal}.      
    }~\label{Fig:Schematic}
\end{figure}

\emph{Introduction}.~Non-Hermitian (NH) operators, which typically exhibit complex eigenspectra, often host unusual phenomena, the most prominent being the NH skin effect, wherein the corresponding left and right eigenvectors accumulate near opposite ends of the system~\cite{Bergholtz2021, Zhang2022, Okuma2023, Wang2024}. The NH skin effect generally requires open boundary conditions (OBCs), unless boundaries occur in the interior of the system, as in crystals with lattice defects~\cite{ Sun2021, Schindler2021, Bhargava2021, Panigrahi2022} and fractal lattices~\cite{Manna2023}, giving rise to inner NH skin effects that can persist even under periodic boundary conditions (PBCs). Here, we show that a family of NH operators exhibits, over an extended parameter regime, not only a real definite eigenvalue spectrum but also a peculiar phenomenon termed \emph{Hilbert space staggering} (HSS), defined shortly. Such a phenomenon persists irrespective of the system dimensionality, boundary conditions (periodic or open), and filling fraction (half or full), and relies on a minimal set of Clifford-algebraic criteria.  HSS can arise from simple realizations of lattice-based non-reciprocal hopping amplitudes, as illustrated in Fig.~\ref{Fig:Schematic}, and can be experimentally observed in platforms capable of separately measuring right and left eigenvectors, including classical metamaterials such as topolectric circuits~\cite{Helbig2020}, and photonic~\cite{Weidemann2020} and acoustic~\cite{Zhong2026} lattices.

\begin{figure*}[t!]
    \includegraphics[width=0.95\linewidth]{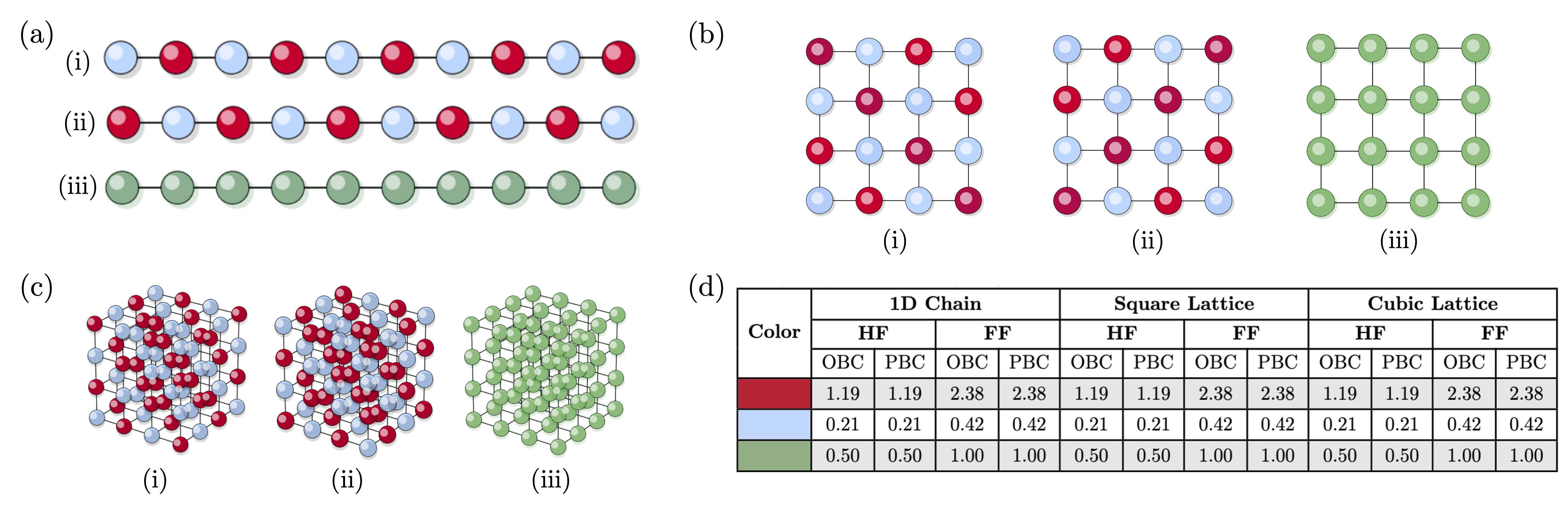}
    \caption{Hilbert space staggering on a (a) one-dimensional chain, (b) square lattice, and (c) cubic lattice with a Semenoff staggered sublattice mass operator $\hat{h}_{\rm mass}$ in Eq.~\eqref{eq:NH_general}, where $\hat{h}_0$ stems from nearest-neighbor real hopping. In each subfigure, panels (i), (ii), and (iii) show the right ($n_i^{\rm R}$), left ($n_i^{\rm L}$), and biorthogonal ($n_i^{\rm B}$) local occupation densities, respectively. The right and left densities exhibit opposite sublattice staggering, manifesting the Hilbert space staggering, while the biorthogonal density remains uniform. Panel (d) summarizes the corresponding values at half filling (HF) and full filling (FF) under open boundary condition (OBC) and periodic boundary condition (PBC) for $\alpha=-0.7$. See Fig.~\ref{Fig:1D_sem_kek_hal} for explicit results.  
    }
    \label{Fig:1d_2d_3d}
\end{figure*}

\begin{figure*}[t!]
    \includegraphics[width=0.95\textwidth]{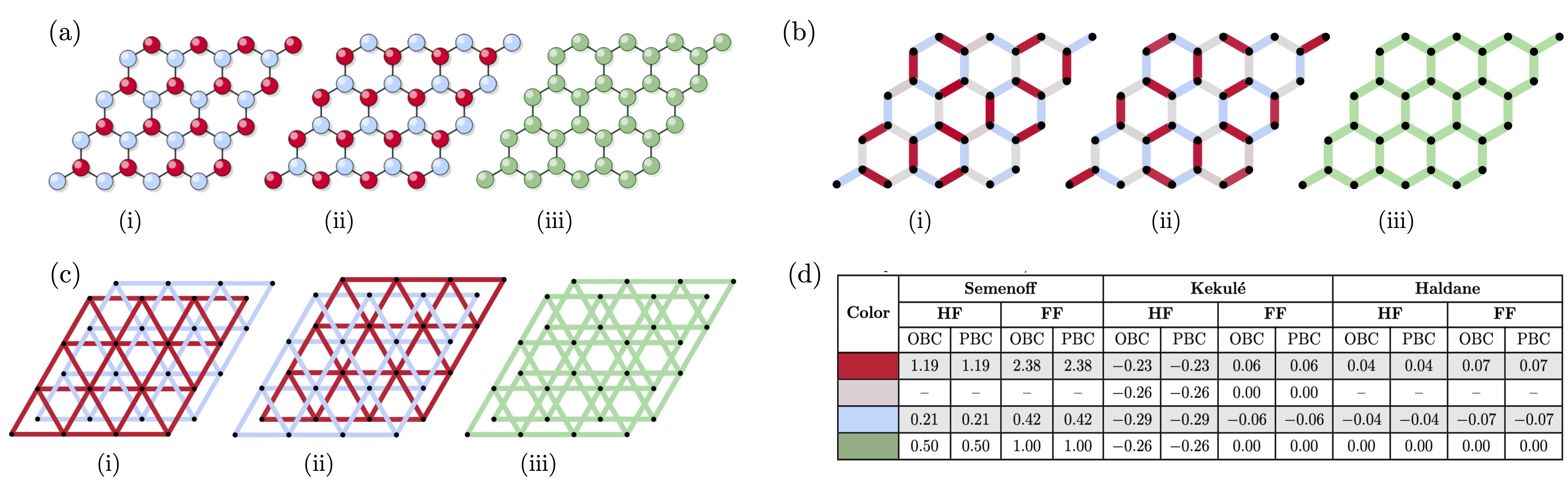}
    \caption{Hilbert space staggering on the honeycomb lattice with a (a) Semenoff, (b) Kekul\'e, and (c) Haldane masses, representing $\hat{h}_{\rm mass}$ in Eq.~\eqref{eq:NH_general}, where $\hat{h}_0$ stems from nearest-neighbor real hopping. In each subfigure, panels (i), (ii), and (iii) show the right (R), left (L), and biorthogonal (B) expectation values of $\hat{h}_{\rm mass}$, respectively, for (a) onsite density $n_i^{\rm R,L,B}$, (b) nearest-neighbor real bond order $\chi_{\langle ij\rangle}^{\rm R,L,B}$ [Eq.~\eqref{eq:Kekule_expectation}], and (c) next-nearest-neighbor imaginary bond order $\chi_{\langle\!\langle ij\rangle\!\rangle}^{\rm R,L,B}$ [Eq.~\eqref{eq:Haldane_expectation}]. For Semenoff and Haldane masses, the right and left sectors exhibit opposite sublattice staggering, while the corresponding biorthogonal quantity is uniform. For the Kekul\'e mass, the bond order follows the nearest neighbor modulation pattern associated with the enlarged (trippled) unit cell, which is interchanged between the right and left sectors, but cancels in the biorthogonal sector. Panel (d) summarizes the corresponding values at half filling (HF) and full filling (FF) under open boundary condition (OBC) and periodic boundary condition (PBC) for $\alpha=-0.7$. The entries for the Kekul\'e order at HF denote thermodynamic limit ($1/L \to 0$ where $L$ is the linear system size in each direction) values from finite size scaling. See Fig.~\ref{Fig:1D_sem_kek_hal} for explicit results.
    }
    \label{Fig:sem_kek_hal}
\end{figure*}

\begin{figure*}[t!]
    \includegraphics[width=0.90\textwidth]{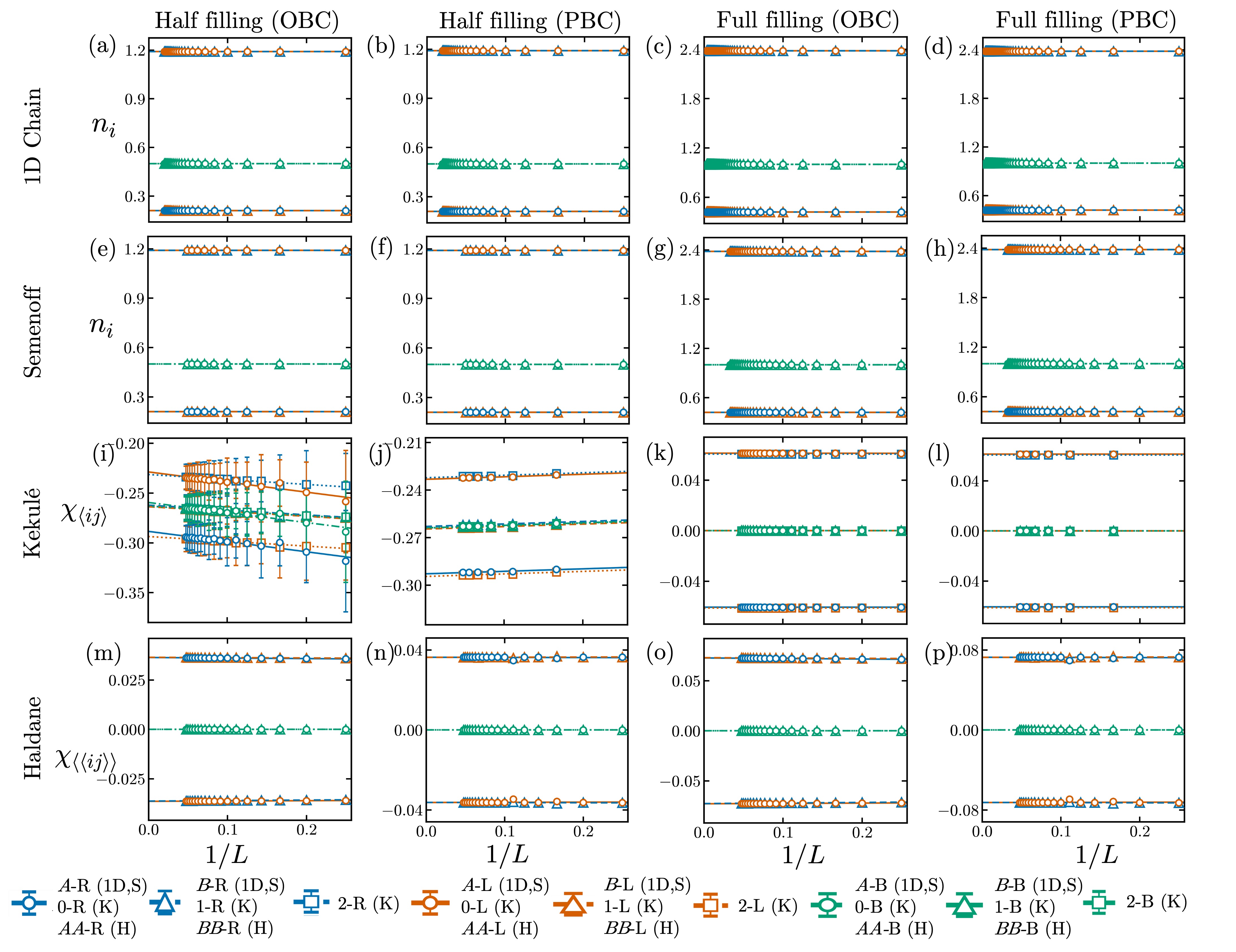}
    \caption{System size dependence of Hilbert space staggering for representative models. Subfigures (a)-(d) [(e)-(h)] correspond to the results with a Semenoff mass on 1D chains [honeycomb lattice], and subfigures (i)-(l) and (m)-(p) correspond to results with a Kekul\'e mass and a Haldane mass, respectively, on the honeycomb lattice. Columns correspond to half filling (first and second) and full filling (third and fourth) with open boundary condition (first and third) and periodic boundary condition (second and fourth). In the legends, the symbols 1D, S, K, H in the brackets correspond to 1D chain, Semenoff, Kekul\'e, and Haldane masses, respectively. For the former two cases, $A$ and $B$ denote two sublattices. For the Kekul\'e model, $0$, $1$, and $2$ denote the three inequivalent nearest neighbor bonds in the enlarged unit cell. For the Haldane model, $AA$ and $BB$ denote next nearest neighbor bonds on the $A$ and $B$ sublattices, respectively. Each point shows the mean and standard deviation of the corresponding local quantity over equivalent sites or bonds. All the results are obtained for $\alpha=-0.7$.
    }
    \label{Fig:1D_sem_kek_hal}
\end{figure*}

Consider an NH operator constructed from two Hermitian operators $\hat{h}_0$ and $\hat{h}_{\rm mass}$, satisfying $\{ \hat{h}_0, \hat{h}_{\rm mass} \}=0$ and $\hat{h}^2_{\rm mass}={\mathbf I}_D$ ($D$-dimensional identity matrix), as
\begin{equation}\label{eq:NH_general}
    \hat{h}_{\mathrm{NH}} = \hat{h}_0 + \alpha \; \hat{h}_{\mathrm{mass}} \; \hat{h}_0,
\end{equation}
where $\alpha$ is a real parameter~\cite{Juricic2024, Leong2026}. The spectrum of $\hat{h}_{\mathrm{NH}}$ follows from that of $\hat{h}_0$ through a uniform rescaling, $E_n = \sqrt{1-\alpha^2} \; \varepsilon_n$, where $\varepsilon_n$ ($E_n$) denotes the $n$th eigenvalue of $\hat{h}_0$ ($\hat{h}_{\rm NH}$). Thus, for $|\alpha|<1$, the spectrum remains purely real, while the expectation values of $\hat{h}_{\mathrm{mass}}$ in the Hilbert spaces of the right and left eigenvectors exhibit symmetry-breaking patterns with opposite signs. In contrast, its biorthogonal expectation value remains spatially uniform, indicating the absence of physical symmetry breaking. We term this phenomenon HSS and the corresponding results are presented in Figs.~\ref{Fig:1d_2d_3d}-\ref{Fig:1D_sem_kek_hal}.

\emph{Proof}.~In the eigenbasis of the operator $\hat{h}_{\rm mass}$, we find
\begin{equation}~\label{eq:bipartite}
    \hat{h}_{0} =
    \begin{pmatrix}
        {\boldsymbol 0} & {\mathbf T} \\
        {\mathbf T}^\dagger & {\boldsymbol 0}
    \end{pmatrix}
    \: \text{and} \: \hat{h}_{\rm mass}={\rm diag}.({\mathbf I}_{D/2}, -{\mathbf I}_{D/2}).
\end{equation}
This is the sublattice or chiral basis, since $\hat{h}_{\rm mass}$ generates the sublattice (chiral) symmetry of $\hat{h}_0$, namely $\{ {\hat h}^{\rm res}_0, {\hat h}_{\rm mass} \}=0$~\cite{Ryu2010}. Accordingly, the upper and lower blocks represent sublattices $A$ and $B$, respectively, coupled by ${\mathbf T}$ and ${\mathbf T}^\dagger$, while ${\boldsymbol 0}$ denotes a null matrix. For $|\alpha|<1$, $\hat{h}_{\mathrm{NH}}$ is related to the \emph{rescaled} Hermitian operator $\hat{h}_0^{\mathrm{res}} = \sqrt{1-\alpha^2} \; \hat{h}_0$ through the similarity transformation
\allowdisplaybreaks[4]
\begin{equation}~\label{eq:simtrans}
    \hat{h}_{\text{NH}} = e^{\theta \hat{h}_{\text{mass}}/2} \:\: \hat{h}_0^\text{res} \:\: e^{-\theta \hat{h}_{\text{mass}}/2} \equiv S \; \hat{h}_0^\text{res} S^{-1},
\end{equation}
where $\theta = {\rm arctanh}(\alpha)$ and $S = e^{\theta \hat{h}_{\mathrm{mass}}/2}$.

Let $U$ be the unitary matrix whose columns are the orthonormal eigenvectors of $\hat{h}_0^{\mathrm{res}}$. The right and left eigenvector matrices of $\hat{h}_{\mathrm{NH}}$ are then $R=SU$ and $L=S^{-1}U$, respectively, yielding $R_{ij} = e^{\theta m_i/2}U_{ij}$ and $L_{ij} = e^{-\theta m_i/2}U_{ij}$. Here, $R$ ($L$) is obtained by columnwise arranging the right (left) eigenvectors with $R_{ij}$ ($L_{ij}$) denoting its matrix elements. The index $i$ labels the lattice site, or more generally, the local orbital degree of freedom, with $m_i=+1$ ($-1$) for $i\in A$ ($B$), while $j$ labels the eigenstates. The right (R), left (L), and biorthogonal (B) local occupation weights are then
\allowdisplaybreaks[4]
\begin{eqnarray}~\label{eq:localdensity_expectation}
&&n_{i}^{\rm R} = \sum_j |R_{ij}|^2 = e^{\theta m_i} \sum_j |U_{ij}|^2, \:\:
n_{i}^{\rm L} = \sum _j |L_{ij}|^2 \nonumber \\
&=& e^{-\theta m_i} \sum_j |U_{ij}|^2, \: \text{and} \:
n_{i}^{\rm B} = \sum_j L_{ij}^{*}R_{ij} = \sum_j |U_{ij}|^2.\quad \:
\end{eqnarray}
The left and right local occupation weights at each site show opposite (staggered) dependence, manifesting a density modulations across the $A$ and $B$ sublattices, whereas its biorthogonal counterpart remains uniform; together constituting the phenomenon of HSS.

For full filling (FF), corresponding to occupying all $D$ eigenstates, and half filling (HF), corresponding to occupying the $D/2$ lowest-energy eigenstates, we obtain
\begin{equation}
\sum_{j=1}^{D}|U_{ij}|^2 = (UU^\dagger)_{ii} = 1 
\; \text{and} \;
\sum_{j=1}^{D/2}|U_{ij}|^2 = 1/2, 
\end{equation}
respectively. The first relation follows from completeness, while the second one follows from the sublattice (chiral) symmetry of ${\hat h}^{\rm res}_0$. Since $\hat{h}_{\rm NH}$ also possesses such a symmetry, encoded by $\{ {\hat h}_{\rm NH}, {\hat h}_{\rm mass} \}=0$, we obtain the following predictions for the local occupation numbers
\allowdisplaybreaks[4]
\begin{equation}~\label{Eq:fflocaldensitiesgeneral}
n_i^{{\rm R},\ell}=\kappa_{_\ell} \; \exp \left( m_i\theta \right), \:
n_i^{{\rm L},\ell}=\kappa_{_\ell} \; \exp \left(-m_i\theta \right), \:
n_i^{{\rm B},\ell}=\kappa_{_\ell}
\end{equation}
where $\exp(\theta)=\sqrt{(1+\alpha)/(1-\alpha)}$, and $\kappa_{_\ell}=1$ and $1/2$ for $\ell= {\rm FF}$ and ${\rm HF}$, respectively. Next, we establish HSS and quantitatively verify the predictions of Eq.~\eqref{Eq:fflocaldensitiesgeneral} from lattice-based numerical simulations.

\emph{Lattice models}.~We first consider a one-dimensional (1D) chain and square, cubic, and honeycomb lattices, with $\hat{h}_0$ given by the nearest-neighbor (NN) tight-binding Hamiltonian in each case. In the former three monatomic systems, NN sites can be assigned to $A$ and $B$ sublattices, whereas in the honeycomb lattice they belong to two interpenetrating triangular sublattices. Since the sublattice labeling is arbitrary in all four cases, each system possesses an Ising-like sublattice-exchange symmetry. Thus, the NN tight-binding model gives rise to an emergent bipartite structure in the 1D chain, square lattice, and cubic lattice, whereas bipartiteness is an intrinsic microscopic symmetry of the honeycomb lattice.

In all these cases, $\hat{h}_0$ assumes the block off-diagonal form of Eq.~\eqref{eq:bipartite}, while $\hat{h}_{\rm mass}$ represents an onsite potential with opposite signs on the two sublattices. Since $\{ \hat{h}_0, \hat{h}_{\rm mass} \}=0$, adding $\hat{h}_{\rm mass}$ to $\hat{h}_0$ opens a uniform, isotropic gap in the spectrum, hence its designation as a \emph{mass}. Originally introduced by Semenoff for the honeycomb lattice~\cite{Semenoff1984}, this mass term can be realized on any bipartite lattice, whether the bipartiteness is emergent or microscopic, and in any dimension~\cite{Leong2026}. We therefore refer to it generically as the Semenoff mass. In contrast, when incorporated into the NH operator $\hat{h}_{\rm NH}$ [Eq.~\eqref{eq:NH_general}], the mass term merely squeezes the entire spectrum of $\hat{h}_0$ toward the band center (zero energy) by an overall factor of $\sqrt{1-\alpha^2}$. Consequently, the NH construction preserves the characteristic density of states of its Hermitian counterpart: constant near zero energy on the 1D chain and cubic lattice, linearly vanishing (logarithmically diverging) on the honeycomb (square) lattice. With these choices of $\hat{h}_0$ and $\hat{h}_{\rm mass}$, the NH operator takes the form
\allowdisplaybreaks[4]
\begin{equation}
\hat{h}_{\rm NH}= \begin{pmatrix}
        {\boldsymbol 0} & (1+\alpha) \; {\mathbf T} \\
        (1-\alpha) \; {\mathbf T}^\dagger & {\boldsymbol 0}
    \end{pmatrix}.
\end{equation}
Thus, a simple yet instructive realization of an NH operator exhibiting HSS involves NN hopping amplitude $1-\alpha$ ($1+\alpha$) along the $A \to B$ ($B \to A$) direction, as illustrated in Fig.~\ref{Fig:Schematic}. For real hopping amplitudes, ${\mathbf T}^\dagger \equiv {\mathbf T}^\top$, where $\top$ denotes transposition. We numerically diagonalize $\hat{h}_0$ and construct the matrices $R$ and $L$ using the similarity transformation. Subsequently, the local densities are computed using Eq.~\eqref{eq:localdensity_expectation} and compared with Eq.~\eqref{Eq:fflocaldensitiesgeneral}.

As shown in Figs.~\ref{Fig:1d_2d_3d}-\ref{Fig:1D_sem_kek_hal}, the right and left local occupation densities exhibit staggered sublattice patterns on the 1D chain and honeycomb lattice, whereas their biorthogonal counterparts remain spatially uniform at both HF and FF, under both PBCs and OBCs. Moreover, the right and left occupation densities exhibit opposite deviations from their uniform values on every site, irrespective of the filling fractions or boundary conditions. The analogous results for square and cubic lattices are presented in the Supplemental Material (SM)~\cite{SM_HSS}. Together, these findings establish the proposed HSS scenario. Furthermore, for $\alpha=-0.7$, we explicitly verify the predictions of Eq.~\eqref{Eq:fflocaldensitiesgeneral}, leading to (within numerical errorbars)
\allowdisplaybreaks[4]
\begin{align}
n_{i\in A}^{\rm R,\ell}=n_{i\in B}^{\rm L,\ell} & = e^{\theta} \kappa_{_\ell} \simeq 0.42 \kappa_{_{\ell}},
    \nonumber\\
n_{i\in B}^{\rm R,\ell}=n_{i\in A}^{\rm L,\ell} & =  e^{-\theta} \kappa_{_\ell} \simeq 2.38 \kappa_{_\ell}, \:
n_{i\in A}^{\rm B,\ell}=n_{i\in B}^{\rm B,\ell} = \kappa_{_\ell}.
\end{align}
Here, $\ell= {\rm HF}$ and ${\rm FF}$, with $\kappa_{_\ell}=1/2$ and $1$, respectively.

Interestingly, replacing real $\alpha$ with $i\alpha$ in Eq.~\eqref{eq:NH_general} renders the operator Hermitian~\cite{Roy2026}. As shown in the SM, the sublattice staggering observed in the right and left Hilbert spaces of the NH operator vanishes identically in this Hermitian counterpart, establishing non-Hermiticity as the sole origin of the local-density staggering~\cite{SM_HSS}.

As a final remark, the momentum quantization under PBCs can produce a \emph{degenerate} zero-energy manifold, rendering the HF prescription ambiguous. To resolve this ambiguity, we perform a singular value decomposition of ${\mathbf T}$, obtaining the singular values $s_a \geq 0$ with $a=1,\ldots,D/2$, and the corresponding orthonormal left and right singular vectors, $\psi_a$ and $\phi_a$, respectively~\cite{Bhasin2025}. They satisfy ${\mathbf T}\phi_a = s_a\psi_a$ and ${\mathbf T}^\dagger\psi_a = s_a\phi_a$, making $\psi_a$ and $\phi_a$ eigenvectors of ${\mathbf T}{\mathbf T}^\dagger$ and ${\mathbf T}^\dagger {\mathbf T}$, respectively, with eigenvalue $s_a^2$. The corresponding eigenstates of $\hat{h}_{0}$ are $|\Psi_a^\pm\rangle = \frac{1}{\sqrt{2}} (\psi_a \,\, \pm\phi_a)^\mathrm{T}$, with eigenvalues $\varepsilon_a^\pm = \pm s_a$. Within the zero-energy subspace at HF, we keep $|\Psi_a^-\rangle$ filled, ensuring that each occupied state carries equal weight of $1/2$ on both sublattices. This prescription eliminates the arbitrariness in selecting occupied zero modes and prevents spurious sublattice imbalance.

\emph{Flexibility}.~We now consider a broader class of NH operators of the form given in Eq.~\eqref{eq:NH_general}, obtained by relaxing the conditions $\hat{h}_{\mathrm{mass}}^2 = \mathbf{I}_D$ and/or $\{\hat{h}_0,\hat{h}_{\mathrm{mass}}\} = 0$, while retaining the Hermiticity of $\hat{h}_0$ and $\hat{h}_{\mathrm{mass}}$, to establish the robustness of HSS. Writing $\hat{h}_{\mathrm{NH}} = F\hat{h}_0$, where $F = \mathbf{I} + \alpha\hat{h}_{\mathrm{mass}}$, and defining $\hat{h}_0^F = F^{1/2}\hat{h}_0 F^{1/2}$, we obtain the similarity relation $\hat{h}_{\mathrm{NH}} = S^F \hat{h}_0^F (S^F)^{-1}$. For positive-definite $F$, $S^F=F^{1/2}$ is Hermitian and invertible, ensuring that $\hat{h}_0^F$ is Hermitian. Consequently, $\hat{h}_{\mathrm{NH}}$ has a purely real spectrum. As shown in the SM, a sufficient condition for the positive definiteness of $F$ is~\cite{SM_HSS}
\begin{equation}~\label{eq:F_positivity_bound}
     |\alpha| \bigl(\mu_{\max}+ \max   {_i} \sum_j n_{ij} |t_{ij}|\bigr) < 1,
\end{equation}
following from an upper bound on the row sums of the absolute matrix elements of $\hat{h}_{\mathrm{mass}}$. Here, $\mu_{\max}=\max_i|\mu_i|$ is the largest absolute onsite coefficient in $\hat{h}_{\mathrm{mass}}$ and for a given site $i$, $n_{ij}$ counts the hopping bonds incident on site $j$ with amplitude $t_{ij}$. Honeycomb lattice offers a unique opportunity to study HSS in terms of such mass orders, namely the Kekul\'e~\cite{Hou2007, Roy2010} and Haldane~\cite{Haldane1988} masses.

For the Kekul\'e mass none of the two conditions hold exactly in real space representation. We then introduce a modulated real NN hopping, captured by~\cite{Hou2007, Roy2010} 
\begin{eqnarray}
    \hat{h}_{\rm mass} \to \hat{h}^{\rm Kek}_{\rm mass} = \sum_{x,y}\sum_{\ell=0}^{2} \Delta_{x,y}^{(\ell)}
    \left( |A_{x,y}\rangle\langle B_{x,y;\ell}| + \mathrm{H.c.}
    \right),
\end{eqnarray}
that triples the unit cell. Here, $(x,y)$ labels the unit cells with integer $x$ and $y$, $\ell=0,1,2$ labels the three NN bonds with amplitudes $\Delta_{x,y}^{(\ell)} = t_2 \cos\left[ \phi_{\rm Kek} -\frac{2\pi}{3}(x-y)-\frac{2\pi}{3}\ell \right]$, $\mathrm{H.c.}$ represents Hermitian conjugate, and $|A_{x,y}\rangle$ and $|B_{x,y;\ell} \rangle$ are site localized states on $A$ sublattice at $(x,y)$ and $B$ sublattice connected to $A$ sublattice along the $\ell$th bond, respectively. The Kekul\'e modulation strength is set to be $t_2=0.1$. We choose a gauge $\phi_{\rm Kek}=\pi/6$. As now the onsite coefficients vanish and each site has three NN bonds, the sufficient condition from Eq.~\eqref{eq:F_positivity_bound} gives $3|\alpha||\Delta_{x,y}^{(\ell)}|<1$. The right, left, and biorthogonal expectation values of the real Kekul\'e order are  
\allowdisplaybreaks[4]
\begin{align}~\label{eq:Kekule_expectation}
    \chi_{\langle ij\rangle}^{\rm R} &=  \mathrm{Re}\sum_{\beta\in\mathrm{occ}}
    R_{i\beta}^{*}R_{j\beta}, \;
    \chi_{\langle ij\rangle}^{\rm L} = \mathrm{Re} \sum_{\beta\in\mathrm{occ}}
    L_{i\beta}^{*}L_{j\beta}, \nonumber \\
    \text{and} \:\: & \chi_{\langle ij\rangle}^{\rm B} = \mathrm{Re}\sum_{\beta\in\mathrm{occ}} L_{i\beta}^{*}R_{j\beta},
\end{align}
respectively, where $\langle ij\rangle$ denotes a NN bond, and the summation (indexed by $\beta$) is over the occupied states.

Figs.~\ref{Fig:sem_kek_hal} and~\ref{Fig:1D_sem_kek_hal} establish HSS with the Kekul\'e mass, however, with nontrivial dependence on system size and boundary conditions, especially at HF. With $\hat{h}_{\rm mass}$ capturing the Kekul\'e mass, $\hat{h}_{\rm NH}$ contains block diagonal elements, forbidding singular value decomposition to remove arbitrariness in choosing occupied zero energy modes. Thus we show both mean values and standard deviations of Kekule order [Eq.~\eqref{eq:Kekule_expectation}] along all three bonds [Figs.~\ref{Fig:1D_sem_kek_hal}(i)-\ref{Fig:1D_sem_kek_hal}(l)], and report values extrapolated to the thermodynamic limit [Fig.~\ref{Fig:sem_kek_hal}(d)], together endorsing HSS.

For the Haldane mass, we implement complex next NN hopping between sites on the same sublattice~\cite{Haldane1988}
\begin{equation}
    \hat{h}_{\rm mass} \to \hat{h}_{\mathrm{mass}}^{\mathrm{Hal}} = t_2\sum_{\langle\!\langle i,j\rangle\!\rangle}
    (e^{i\nu_{ij}\phi} |i\rangle\langle j| + \mathrm{H.c.}),
\end{equation}
where where $i$ and $j$ label next NN sites, $\nu_{ij}=\pm1$ specifies the orientation of the next NN hopping according to the Haldane convention with magnitude $t_2$, set to be $0.1$. We choose $\phi=\pi/2$, such that the next NN hopping amplitudes are purely imaginary, $e^{i\nu_{ij}\phi}=i\nu_{ij}$. The Haldane mass matrix always anticommutates with NN tight-binding Hamiltonian when we impose PBCs, while such a relation is recovered only in the thermodynamic limit with OBCs. For the Haldane mass term, the onsite coefficients vanish and each site has six next NN bonds, rendering the sufficient condition $6|\alpha|\,|t_{2}|<1$ from Eq.~\eqref{eq:F_positivity_bound}.

The right, left, and biorthogonal expectation value of the imaginary Haldane order are 
\allowdisplaybreaks[4]
\begin{align}~\label{eq:Haldane_expectation}
\chi_{\langle \! \langle ij\rangle \! \rangle}^{\rm R} &= \mathrm{Im} \sum_{\beta\in\mathrm{occ}} R_{i\beta}^{*}R_{j\beta}, \;
\chi_{\langle \!\langle ij \rangle\!\rangle}^{\rm L} = \mathrm{Im}\sum_{\beta\in\mathrm{occ}} L_{i\beta}^{*}L_{j\beta}, \nonumber \\
\text{and} \:\: & \chi_{\langle\!\langle ij\rangle\!\rangle}^B = \mathrm{Im}\sum_{\beta\in\mathrm{occ}} L_{i\beta}^{*}R_{j\beta},
\end{align}
respectively. With $\hat{h}_{\rm mass}$ being represented by the Haldane mass, Fig.~\ref{Fig:sem_kek_hal} and Figs.~\ref{Fig:1D_sem_kek_hal}(m)-\ref{Fig:1D_sem_kek_hal}(p) show HSS without any dependence on the system size, and irrespective of the filling fractions and boundary conditions.

\emph{Summary and discussions}.~To summarize, we demonstrate HSS in an entire family of NH operators [Eq.~\eqref{eq:NH_general}], driven by the mass matrix in their anti-Hermitian component. Specifically, the mass operator exhibits symmetry-breaking patterns of opposite signs when evaluated using the right and left eigenvectors, a feature absent in its biorthogonal counterpart. Most strikingly, unlike the NH skin effect~\cite{Bergholtz2021, Zhang2022, Okuma2023, Wang2024}, HSS is insensitive to boundary conditions and thus more universal. We further establish its robustness against small deviations from the requisite Clifford-algebraic criteria. HSS can be experimentally realized on various classical metamaterial platforms, including acoustic~\cite{Zhong2026} and photonic~\cite{Weidemann2020} lattices and topolectric circuits~\cite{Helbig2020}, which allow the engineering of simple non-reciprocal hopping patterns (Fig.~\ref{Fig:Schematic}) and independent measurements of the right and left eigenvectors of the resulting NH operators. For simplicity, we have not included spin degrees of freedom in our construction. However, since the honeycomb lattice supports various spin-dependent mass terms~\cite{Ryu2009, Szabo2021}, incorporating them into $\hat{h}_{\rm mass}$ would naturally lead to spin-HSS, with potential applications in spintronics. Similarly, superconducting mass terms in $\hat{h}_{\rm mass}$ could give rise to Majorana-HSS, with possible implications for quantum computation. These fundamental and technologically promising avenues, enabled by the universal and robust mechanism of HSS, offer exciting directions for future research.

\emph{Acknowledgments}.~P.B.\ acknowledges financial support from the Prime Minister's Research Fellowship (PMRF) and thanks her Ph.D.\ supervisor, Tanmoy Das, for helpful discussions. B.R.\ was supported by the NSF CAREER Grant No.\ DMR-2238679 and  thanks ANRF, India, for support through the Vajra scheme VJR/2022/000022.

\bibliography{biblio_HSS}

\end{document}